\PassOptionsToPackage{percent}{overpic}
\documentclass[letterpaper, 10 pt, conference]{ieeeconf}  %

\IEEEoverridecommandlockouts                              %
\usepackage[hidelinks]{hyperref}

\usepackage{amsmath,amssymb,amsfonts,mathtools,amsthm}
\usepackage{cite}
\usepackage{graphicx,subcaption}
\usepackage{xcolor}
\usepackage{cuted}
\usepackage{algorithm}      %
\usepackage{algpseudocode}
\makeatletter %
\renewcommand\fs@ruled{\def\@fs@cfont{\bfseries}\let\@fs@capt\floatc@ruled\def\@fs@pre{\kern4.5pt\hrule height.8pt depth0pt \kern2pt}\def\@fs@post{\kern2pt\hrule\relax}\def\@fs@mid{\kern2pt\hrule\kern2pt}\let\@fs@iftopcapt\iftrue}
\makeatother
\usepackage{float}
\usepackage{dblfloatfix}
\usepackage[percent]{overpic} 
\usepackage[utf8]{inputenc}   %
\usepackage[T1]{fontenc}      %
\usepackage{lmodern}          %
\usepackage{times}
\usepackage{sidecap}
\usepackage{booktabs}

\makeatletter
\let\NAT@parse\undefined
\makeatother
\usepackage[numbers]{natbib}

\newtheorem{proposition}{Proposition}[section]

\newtheorem{remark}{Remark}

\title{\LARGE \bf
Data-Enabled Local Reach-Avoid Control Near Saddle Equilibria with a Neuronal Interpretation
}

\author{{\'A}bel S\'agodi, Joshua L. Pughe-Sanford, Xuehao Ding, and Dmitri B. Chklovskii%
\thanks{{\'A}. S\'agodi is with the Champalimaud Centre for the Unknown, Champalimaud Foundation, Lisbon, Portugal, and the Center for Computational Neuroscience, Flatiron Institute, Simons Foundation, New York, NY, USA
        {\tt\small abel.sagodi@research.fchampalimaud.org}}%
\thanks{J. L. Pughe-Sanford and X. Ding are with the Center for Computational Neuroscience, Flatiron Institute, Simons Foundation, New York, NY, USA
        {\tt\small \{jpughesanford, xding\}@flatironinstitute.org}}%
\thanks{D. B. Chklovskii is with the Neuroscience Institute, NYU Langone Medical Center, New York, NY, USA, and the Center for Computational Neuroscience, Flatiron Institute, Simons Foundation, New York, NY, USA
        {\tt\small mitya@flatironinstitute.org}}%
}

\usepackage{eso-pic}
\AddToShipoutPictureFG*{\AtPageLowerLeft{\put(0,30){\makebox[\paperwidth]{\parbox{0.86\paperwidth}{\centering\scriptsize
\copyright\,2026 IEEE. Personal use of this material is permitted. Permission from IEEE must be obtained for all other uses, in any current or future media, including reprinting/republishing this material for advertising or promotional purposes, creating new collective works, for resale or redistribution to servers or lists, or reuse of any copyrighted component of this work in other works.}}}}}

\begin{document}

\maketitle
\thispagestyle{empty}
\pagestyle{empty}

\begin{abstract}
Control is often most valuable precisely where autonomous dynamics are most fragile, and neighborhoods of saddle equilibria provide a canonical local setting in which small perturbations can redirect trajectories toward qualitatively different futures. We study a local stochastic reach--avoid control problem near a saddle equilibrium with a single unstable mode. The objective is to steer trajectories toward a desired region along the unstable coordinate while avoiding escape to the opposite side of the saddle, under a quadratic control cost. For dynamics linearized about the saddle, the optimal feedback law admits an explicit scalar form. In the small-noise limit, this controller reduces to a one-sided linear law. We further show that the quantities required by this law can be estimated from passive trajectories, formulating a data-enabled local synthesis procedure. Numerical experiments on a linear saddle, a double-well system and a stochastic pendulum show that the resulting controller approaches the performance of the oracle controller and successfully steers trajectories in noisy reach--avoid tasks, including random linear saddles in up to ten dimensions. In light of the recent proposal interpreting neurons as feedback controllers of their environment, this one-sided deterministic limit suggests a control-theoretic interpretation of rectified responses in natural and artificial neural units.
\end{abstract}

\section{Introduction}
\label{sec:intro}

Near a saddle equilibrium, small perturbations across the stable manifold can redirect trajectories toward different regions of state space. This sensitivity makes saddle neighborhoods a natural setting for studying how local feedback can influence transitions. In this paper, we consider a stochastic reach--avoid control problem near a saddle with a single unstable mode. The objective is to reach a prescribed boundary on the desired side of the saddle before reaching an opposing avoid boundary, while minimizing the expected quadratic control effort.

We formulate the control problem for the linearized dynamics with additive isotropic noise. We define the target and avoid boundaries through the unstable coordinate, obtained by projecting the state onto the left unstable eigenvector, and align the scalar actuation direction with this vector. Under these assumptions, the reach--avoid problem reduces exactly to one dimension. 
The optimal feedback is proportional to the logarithmic derivative of the forward committor, the probability that the uncontrolled process reaches the target boundary before the avoid boundary.
For nonlinear dynamics, this controller provides a local approximation whose accuracy depends on the validity of the linearization.

In the small-noise limit, the optimal feedback converges pointwise in the domain interior to a one-sided linear law. On the desired side of the separatrix, the control vanishes because the autonomous dynamics carry the system toward the target. On the undesired side, the control counteracts the unstable drift, driving the system toward the separatrix. Thus, the rectified linear unit (ReLU) arises naturally as the small-noise limit of the optimal stochastic reach–avoid controller.

When the local dynamics are unknown, we estimate the quantities required by the feedback law from passive trajectories. Our data-enabled procedure combines temporal differences and covariance estimates to infer the unstable direction, local growth rate, projected saddle location, and diffusion strength, and substitutes these estimates into the analytical controller. We establish an identification result for noiseless linear dynamics under sufficient excitation and evaluate the procedure numerically in stochastic settings. Experiments on a non-normal linear saddle, a double-well system, and a stochastic pendulum demonstrate successful reach--avoid control and performance approaching that of a controller constructed from the known local dynamics in the tested regimes. They also illustrate the sensitivity of the method to estimation error and departures from the locally linear regime.

Recent work proposed interpreting biological neurons as data-driven stabilizing feedback controllers of their environment~\citep{moore2024neuron}. We build on this perspective by considering a stochastic reach--avoid control problem near a dynamical saddle with one unstable direction. The resulting feedback is nonlinear even for a linearized plant, and its small-noise limit has a rectified form. This provides a control-theoretic interpretation of rectified neuronal responses in terms of selective intervention near an unstable equilibrium.

Our main contributions are threefold:
\textbf{1)} For linearized saddle dynamics with a single unstable mode, we reduce a reach--avoid control problem to the single unstable coordinate, and show that the control law reduces to a one-sided linear law in the small-noise limit;
\textbf{2)} We develop a data-enabled synthesis procedure based on passive observations and evaluate its performance on linear and nonlinear stochastic systems; and
\textbf{3)} We interpret the resulting rectified feedback within the hypothesis that neurons act as controllers of their environment.

\section{Related Work}
\label{sec:related_work}
Biologically evolved solutions to control problems can reveal novel design principles and inspire new control strategies (\citep{madhav2020synergy} and references therein). 
Applications of control theory in neuroscience have been especially prominent in motor control~\citep{jordan1996computational,kao2021optimal}. 
Within this view, optimal control offers a principled quantitative framework for behavior~\citep{damiani2024stochastic,costa2024optimal}.

Optimal feedback control has also been applied to computations in spiking-neuron circuits, abstracted away from direct muscle control~\citep{deneve2016efficient,costa2024optimal}. 
In contrast to these studies, we analyze analog (graded-potential or firing-rate) neurons and study a reach--avoid control objective.

The idea that individual neurons may steer the state of their environment was recently articulated in~\citep{moore2024neuron}. We extend this hypothesis in three ways. First, whereas~\citep{moore2024neuron} sought to stabilize an unstable environment, we pose a directional objective: avoid an undesired unstable direction and steer toward a desired unstable direction in state space. Second, we derive a multi-step feedback policy rather than the single–time-step law considered in~\citep{moore2024neuron}, see also~\cite{ChunGrusslerLee_COSYNE2025}. Third, unlike~\citep{moore2024neuron}, which injected stochasticity to ensure persistence of excitation in closed-loop learning, we incorporate stochasticity directly in the environmental dynamics used for learning, better reflecting inherently noisy biological settings.

Another recent extension of \cite{moore2024neuron} considered state-transfer, rather than reach--avoid, control in the vicinity of linearized dynamical saddles \cite{behera2026} in the deterministic setting. Whereas they obtained control laws that do not explicitly depend on time approaching the ReLU in the free-horizon case, these laws depend on the start and end states. Moreover, unlike \cite{behera2026} which solved only one- and two-dimensional cases, current work applies to saddles in any number of dimensions as long as only one direction is unstable.

\section{Problem Formulation}

We model the plant (i.e. neuronal environment) as a stochastic, nonlinear, time-invariant dynamical system~\citep{pughe2025neurons}, Fig. 1A,
\begin{equation}
  \label{eq:sde}
  dX_t \;=\; f(X_t)\,dt \;+\; \sqrt{2D}\,dW_t,
\end{equation}
where $X_t\in\mathbb{R}^n$, $f$ is the drift, $D>0$ sets the noise strength, and $W_t$ is a standard Wiener process (so that $W_{t+h}-W_t\sim\mathcal{N}(0,h\,\mathbb{I})$).  
Let $x^\ast$ be a saddle equilibrium: $f(x^\ast)=0$. Translating coordinates so that $x^\ast\mapsto 0$ and linearizing gives the (uncontrolled) Ornstein–Uhlenbeck (OU) approximation
\begin{equation}
  \label{eq:linearization}
  dX_t \;=\; J\,X_t\,dt \;+
\; \sqrt{2D}\,dW_t,
  \qquad J \;=\; \left.\frac{\partial f}{\partial x}\right|_{x^\ast}.
\end{equation}
We write $X_t$ for the stochastic process and $x$ for a generic state at which feedback laws are evaluated.

By \emph{neuronal feedback} we mean that a neuron observes the state $X_t$ of its 
environment and produces a scalar output signal $u(X_t)$ that feeds back into the 
dynamics of that environment via vector $b\in\mathbb{R}^n$. Adding this term to the drift yields the controlled 
OU dynamics
\begin{equation}
  \label{eq:ou_control}
  dX_t \;=\; \big[JX_t + bu(X_t)\big]dt \;+
\; \sqrt{2D}\,dW_t .
\end{equation}
Because process noise in~\eqref{eq:sde} is additive and state-independent, feedback changes where the state spends time but not its diffusion.
An open-loop estimate of $D$ therefore remains valid in closed loop; its accuracy is set by sampling error and by drift misfit outside the linear regime (Table~\ref{tab:neighborhood_ablation}).

Whereas our results apply to $n$-dimensional saddles with one unstable direction, for the sake of clarity, we restrict attention to two dimensions, the lowest dimension that admits a saddle.  
Assume $J$ is (possibly non-normal but) diagonalizable with biorthogonal left/right eigenvectors:
\begin{equation}
  \label{eq:eig}
  J = V\Lambda W^\top,\; 
  \Lambda=\mathrm{diag}(\lambda_s,\lambda_u),\;
  W^\top V = I,\;
  \lambda_s<0<\lambda_u,
\end{equation}
where the columns $v_s,v_u$ of $V$ are right eigenvectors and the columns $w_s,w_u$ of $W$ are the corresponding left eigenvectors ($\|w_i\|=1$).  
Let the \emph{unstable coordinate} be $X_u := w_u^\top X_t$, Fig.~1B. For our control problem, the optimal control direction, in the sense of minimizing control energy for a given magnitude $\|b\|$, is known to align with $w_u$, so we set $b = w_u$.

\begin{figure}[t]
    \centering    
    \vspace*{4.5pt}%
    \begin{overpic}[width=0.48\textwidth]{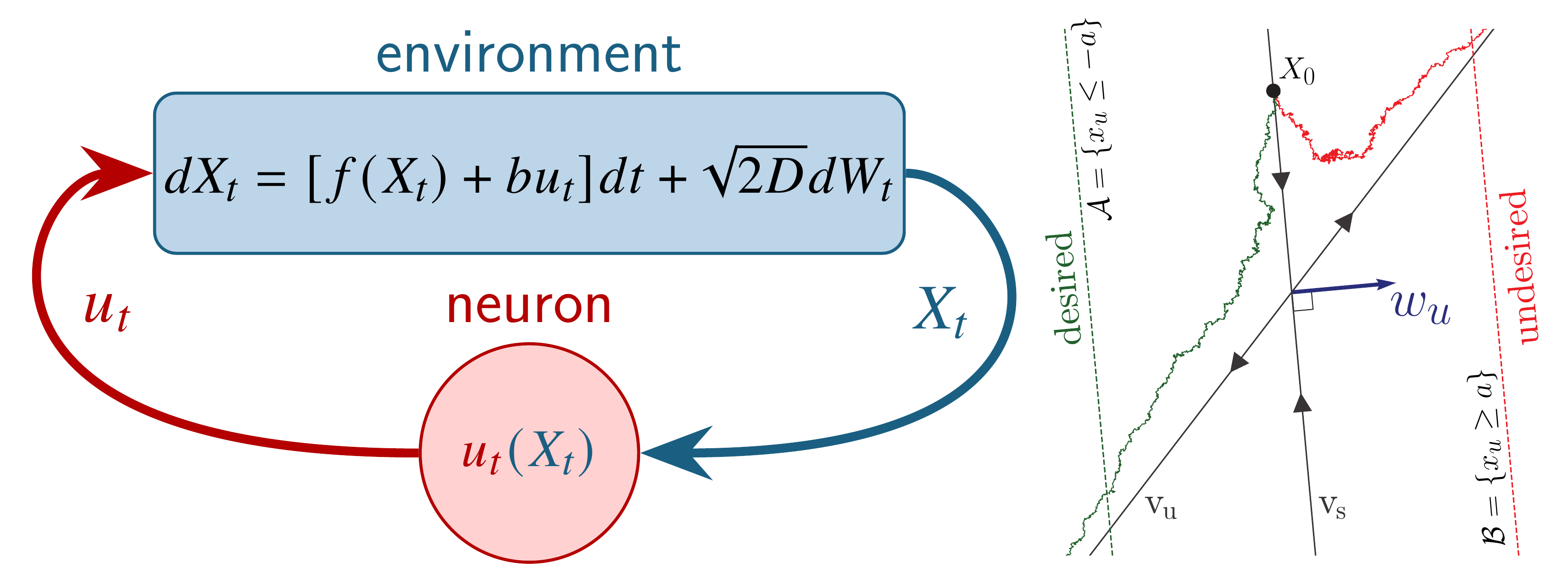}
    \put(2, 32){\Large \textbf{A}}
    \put(62, 32){\Large \textbf{B}}
    \end{overpic}
    \caption{
    (\textbf{A}) Neuron as a feedback controller of its environment (other neurons, body, and external world). The environment evolves as a stochastic dynamical system; the controller applies inputs to steer towards a target while minimizing a quadratic cost. 
    (\textbf{B}) Linearization about a saddle at $x^\ast=0$. Black arrowed lines indicate the right eigenvectors of the Jacobian $J=\left.\frac{\partial f}{\partial x}\right|_{x^\ast}$: one unstable (pointing away from the saddle) and one stable (pointing toward it). The blue arrow denotes the left unstable eigenvector $w_u$ satisfying $w_u^\top J=\lambda_u w_u^\top$ with $\lambda_u>0$. The control goal is to steer trajectories into the desired set (dashed green, $\partial \mathcal A=\{\,w_u^\top  x = -a\,\}$) and away from the undesired set (dashed red, $\partial\mathcal B=\{\,w_u^\top x = a\,\}$). Two example autonomous trajectories from the same initial condition are shown.}
    \label{fig:committor_2d}
    \vspace{-10pt}
\end{figure}

We define absorbing sets in the unstable coordinate
\begin{equation}
\mathcal A = \{x \in \mathbb{R}^n : x_u \le -a\},
\;
\mathcal B = \{x \in \mathbb{R}^n : x_u \ge a\},
\label{eq:absorbing_sets}
\end{equation}
where $\mathcal A$ is the target set and $\mathcal B$ is the avoid set. This choice aligns the local reach--avoid geometry with the unique unstable mode of the linearized dynamics and yields a closed-form scalar control in the single-unstable-mode case. Let $\tau_{\mathcal A}:=\inf\{t\ge 0: X_t\in\mathcal A\}$ and $\tau_{\mathcal B}:=\inf\{t\ge 0: X_t\in\mathcal B\}$ denote the first hitting times of the desired and undesired sets respectively.

For $\beta > 0$, define the following reach--avoid objective
\begin{equation}
C_\beta(u;x)
=
\mathbb{E}_x\!\left[
\frac{1}{2}\int_0^{\tau_{AB}} u(X_t)^2\, dt
+
\beta\, \mathbf{1}\{X_{\tau_{AB}}\in \mathcal B\}
\right],
\label{eq:finite_penalty_cost}
\end{equation}
where $\tau_{AB}:=\min(\tau_{\mathcal A},\tau_{\mathcal B})$. The hard reach--avoid problem is obtained in the limit $\beta \to \infty$, equivalently as the minimum-energy control law conditioned on the event $\tau_{\mathcal A} < \tau_{\mathcal B}$. The expectation $\mathbb{E}[\cdot]$ is taken over sample paths of the controlled process~\eqref{eq:ou_control} under the feedback $u$.

\section{Committor-Based Control}
\label{sec:committor_based_control}

Because the actuation direction, unstable coordinate, and boundary geometry \eqref{eq:ou_control},\eqref{eq:absorbing_sets} are aligned with $w_u$, the reach--avoid problem reduces to a one-dimensional problem in $x_u$~\cite{zhang2016effective, yuan2024optimal, gao2023transition}. Specifically, because $w_u^\top J = \lambda_u w_u^\top$, projection onto the left eigenvector isolates an autonomous 1D coordinate $X_u = w_u^\top(X_t - x^\ast)$ decoupled from stable modes. Since boundaries $\mathcal{A},\mathcal{B}$ depend solely on $X_u$, dynamic programming yields a value function depending strictly on $x_u$. The stationary HJB equation for $\bar V(x_u)$ is
\begin{equation}
0=\min_{u\in\mathbb R}
\left\{
\lambda_u x_u\,\bar V'(x_u) + u\,\bar V'(x_u)
+\frac12 u^2 + D\,\bar V''(x_u)
\right\},
\label{eq:hjb_1d}
\end{equation}
with boundary conditions
\(
\bar V(-a)=0,
\
\bar V(a)=+\infty.
\)
Minimization over the scalar control yields
\begin{equation}
u^*(x_u)=-\bar V'(x_u),
\label{eq:u_from_V_1d}
\end{equation}
and substituting back gives a nonlinear equation,
\begin{equation}
D\,\bar V''(x_u)+\lambda_u x_u\,\bar V'(x_u)-\frac12\bigl(\bar V'(x_u)\bigr)^2=0.
\label{eq:hjb_1d_reduced}
\end{equation}
Eq.\eqref{eq:hjb_1d_reduced} is linearized by defining a desirability or a committor, i.e. the probability, when starting at $x$, to reach the target set before the alternative~\citep{vanden2006towards, gao2023transition,yuan2024optimal},
\begin{equation}
q(x_u)=\exp\!\bigl(-\bar V(x_u)/(2D)\bigr)
\label{eq:hopf_cole_1d}
\end{equation}
in the so-called Hopf-Cole transform reducing \eqref{eq:hjb_1d_reduced} to
\begin{equation}
Dq''(x_u)+\lambda_u x_u\,q'(x_u)=0,
\quad
q(-a)=1,\; q(a)=0.
\label{eq:committor_1d}
\end{equation}
The optimal scalar feedback along the unstable coordinate is $2D$ times the logarithmic derivative of the committor
\begin{equation}
u^*(x_u)=2D\,\frac{d}{dx_u}\log q(x_u).
\label{eq:u_committor_1d}
\end{equation}
The injected control vector is $w_u\,u^*(x_u)$.

\begin{proposition}[One-dimensional committor law near a single-mode saddle]
\label{prop:committor}
Assume $J \in \mathbb{R}^{n\times n}$ has a single unstable eigenvalue $\lambda_u > 0$ with corresponding left eigenvector $w_u$, and let the control direction be $b=w_u$. For the reach--avoid sets
\[
\mathcal A=\{x:w_u^\top x\le -a\},
\qquad
\mathcal B=\{x:w_u^\top x\ge a\},
\]
the value function depends only on the unstable coordinate $x_u=w_u^\top x$. The corresponding committor $q(x_u)$ solves
\begin{equation}
q''(x_u)+2r x_u q'(x_u)=0,
\quad
q(-a)=1,\quad q(a)=0,
\end{equation}
where $r:=\frac{\lambda_u}{2D}$ and is therefore
\begin{equation}
q(x_u)=
\frac{\int_{x_u}^{a} e^{-r y^2}\,dy}
{\int_{-a}^{a} e^{-r y^2}\,dy}.
\end{equation}
The optimal scalar feedback is
\begin{equation}
u^*(x_u)=2D\,\frac{d}{dx_u}\log q(x_u)
=
-\,2D\,\frac{e^{-r x_u^2}}{\int_{x_u}^{a} e^{-r y^2}\,dy},
\label{eq:optimal_scalar_feedback_closed_form}
\end{equation}
and the injected control vector is $w_u\,u^*(x_u)$.
\end{proposition}

\begin{proof}
The reach--avoid problem is exactly reduced to the one-dimensional HJB~\eqref{eq:hjb_1d}. The Hopf--Cole transform~\eqref{eq:hopf_cole_1d} then gives the boundary-value problem~\eqref{eq:committor_1d}. Writing $r=\lambda_u/(2D)$ yields
\[
q''(x_u)+2r x_u q'(x_u)=0,
\qquad q(-a)=1,
\qquad q(a)=0,
\]
whose solution is the stated integral formula. Equation~\eqref{eq:optimal_scalar_feedback_closed_form} follows from \eqref{eq:u_committor_1d}. %
\end{proof}

\begin{figure}[t]
    \centering
    \vspace*{8.5pt}%
    \begin{overpic}[width=0.4\textwidth]{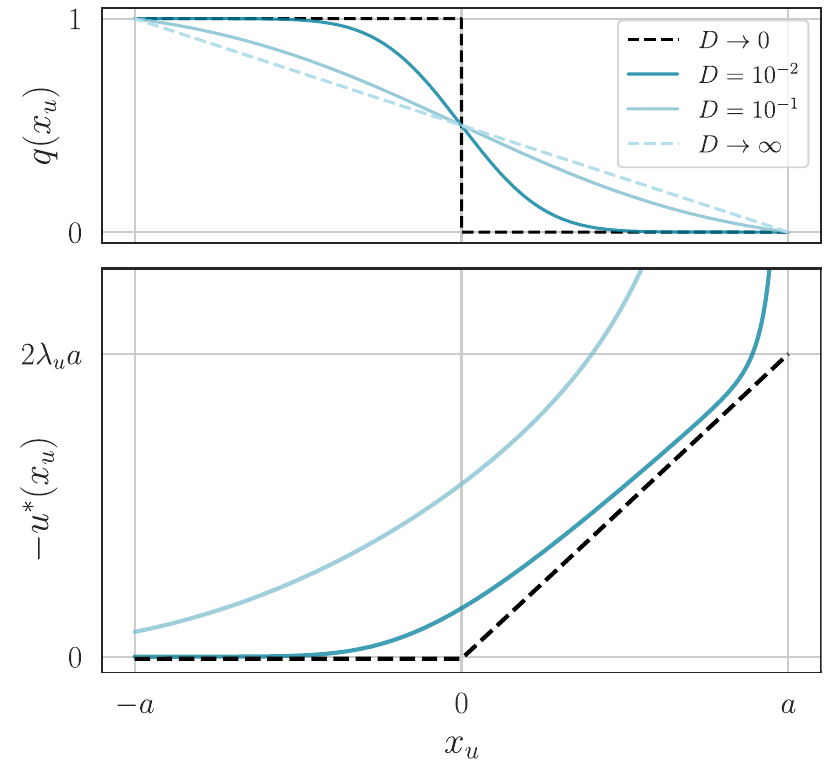}
    \put(2, 88){\Large \textbf{A}}
    \put(2, 55){\Large \textbf{B}}
    \end{overpic}
    \caption{(\textbf{A}) Forward committor along the unstable coordinate $x_u=w_u^\top x$ near a saddle: 
        $q(x_u)$ is the probability of reaching the desired set $\mathcal A=\{x_u\le -a\}$ before the undesired set $\mathcal B=\{x_u\ge a\}$. 
        Across $x_u\in[-a,a]$, $q(x_u)$ decreases monotonically from $1$ (at $\partial\mathcal A$) to $0$ (at $\partial\mathcal B$); the transition sharpens as the noise level $D$ decreases.
        (\textbf{B}) Optimal feedback $u^*(x_u)=2D\,\frac{d}{dx_u}\log q(x_u)$ for varying $D$. 
        In the deterministic limit $D\to 0$, $u^*$ converges to a ReLU-type law ($u^*=0$ for $x_u<0$, $u^*=-2\lambda_u x_u$ for $x_u\ge 0$). 
        The large magnitude near $\partial\mathcal B$ reflects a boundary-layer effect from the barrier terminal cost.}
    \label{fig:Dscaling}
        \vspace{-15pt}
\end{figure}

The control is small on the desired side ($x_u<0$, large denominator) and large on the undesired side ($x_u>0$, small denominator), acting preventively against noise-driven escapes and decisively to drive re-entry (Fig.~\ref{fig:Dscaling}).

\begin{proposition}\label{prop:det_limit}
As $D\to 0$ (i.e.\ $r\to\infty$), the control~\eqref{eq:optimal_scalar_feedback_closed_form} for $x_u \in (-a,a)$ converges to
\vspace{-10pt}
\begin{equation}
  \label{eq:relu_limit}
  u^{\ast}(x)\;\longrightarrow\;
  \begin{cases}
    0, & x_u<0,\\[3pt]
    -2\lambda_u\,x_u, & x_u\ge 0,
  \end{cases}
\end{equation}
a ReLU-type law: zero on the desired side, linear stabilizing feedback along $w_u$ on the undesired side.
\end{proposition}

\begin{proof}
We establish the asymptotics of $\int_{x_u}^{a}e^{-ry^2}\mathrm{d}y$ as $r \to \infty$.

\smallskip\noindent\emph{Case $x_u>0$.}
Integrating by parts via $e^{-ry^2} = -(2ry)^{-1}\frac{d}{dy}e^{-ry^2}$ gives
\begin{equation}\label{eq:ibp}
  \int_{x_u}^{a}e^{-ry^2}\mathrm{d}y
  = \frac{e^{-rx_u^2}}{2rx_u} - \frac{e^{-ra^2}}{2ra}
    - \int_{x_u}^{a}\frac{e^{-ry^2}}{2ry^2}\,\mathrm{d}y.
\end{equation}
Since $a > x_u > 0$, the second term is exponentially subdominant ($a^2>x_u^2$) and the integral remainder shares the leading exponential $e^{-rx_u^2}$, giving $\int_{x_u}^{a}e^{-ry^2}\mathrm{d}y = \frac{e^{-rx_u^2}}{2rx_u}(1+o(1))$.
Substituting into~\eqref{eq:optimal_scalar_feedback_closed_form}: $u^{\ast}\to -2D\cdot 2rx_u = -2\lambda_u\,x_u$.

\smallskip\noindent\emph{Case $x_u<0$.}
Write $\int_{x_u}^{a} = \int_{-a}^{a} - \int_{-a}^{x_u}$. By change of variable $y \mapsto -y$, $\int_{-a}^{x_u}e^{-ry^2}\mathrm{d}y = \int_{-x_u}^{a}e^{-ry^2}\mathrm{d}y$. Applying~\eqref{eq:ibp} to the positive lower limit $-x_u>0$ yields $\int_{-x_u}^{a}e^{-ry^2}\mathrm{d}y = \frac{e^{-rx_u^2}}{-2rx_u}(1+o(1)) \to 0$.
Meanwhile $\int_{-a}^{a}e^{-ry^2}\mathrm{d}y \sim \sqrt{\pi/r}$.
Thus, the denominator in~\eqref{eq:optimal_scalar_feedback_closed_form} is $\sqrt{\pi/r}(1+o(1))$ and the numerator $e^{-rx_u^2}\to 0$ exponentially, giving $u^{\ast}\to 0$.
\smallskip\noindent\emph{Case $x_u=0$.}
Here $\int_{0}^{a}e^{-ry^2}\mathrm{d}y=\tfrac12\sqrt{\pi/r}\,(1+o(1))$, so $u^{\ast}(0)=-\sqrt{8\lambda_u D/\pi}\,(1+o(1))\to 0$, consistent with both branches.
\end{proof}

\begin{remark}[Boundary layer]         
The exact committor formula is $q(x_u) = \frac{\mathrm{erf}(\sqrt{r}\,a)-\mathrm{erf}(\sqrt{r}\,x_u)}{2\,\mathrm{erf}(\sqrt{r}\,a)}$. Its derivative is a Gaussian with width $1/\sqrt{2r} = \sqrt{D/\lambda_u}$. 
The transition between the two branches of~\eqref{eq:relu_limit} therefore occurs in a boundary layer of width $\mathcal{O}(\sqrt{D/\lambda_u})$ around $x_u = 0$.
\end{remark}

\begin{remark}[Distinction from LQR]\label{rem:lqr}
For the scalar system $\dot x=\lambda_ux+u$ with cost $\int_0^\infty(\ell\,x^2+\rho\,u^2)\,\mathrm{d}t$, the Riccati optimal control is $u^*=-(\lambda_u+\sqrt{\lambda_u^2+\ell/\rho})x_u$, which reduces to $u^*=-2\lambda_ux_u$ as $\ell\to0$, recovering the undesired-side branch in~\eqref{eq:relu_limit}. Because the LQR objective is stabilization rather than reach--avoid control, it acts on both sides of the separatrix~\citep{aastrom2021feedback}. 
The committor-based controller also acts on both sides for every $D>0$, although more weakly on the desired side (Fig.~\ref{fig:Dscaling}B), and its small-noise limit~\eqref{eq:relu_limit} acts only on the undesired side.
\end{remark}

\begin{remark}[Boundary distance]\label{rem:boundary}
The half-width $a$ is set by the task and not estimated; by Proposition~\ref{prop:det_limit}, the limiting law~\eqref{eq:relu_limit} does not depend on it.
\end{remark}

\section{Data-Enabled Control}
\label{sec:ddc}
The committor-based control law in \eqref{eq:optimal_scalar_feedback_closed_form} gives a normative prescription for how a neuron could optimally steer the environmental state towards a desired set. Since the neuron does not know the parameters of the external dynamics, these must be inferred from observations. We construct a practical procedure that (i) estimates the required local parameters from open-loop trajectories of the autonomous system and then (ii) implements the controller in closed loop. This serves as a proof-of-principle local synthesis procedure.

\subsection{Parameters required for committor control}
For a data-enabled\footnote{We use `data-enabled' in the sense of learning from observed trajectories, not in the behavioral systems theory sense of~\citep{willems2005note}.} committor-based policy \eqref{eq:optimal_scalar_feedback_closed_form}, we estimate the local saddle parameters $(w_u, \lambda_u, D, x^\ast)$:  
1. \textbf{Unstable left eigenvector $w_u$:} defines the one-dimensional unstable coordinate $x_u = w_u^\top (x - x^\ast)$ along which control is applied;  
2. \textbf{Unstable eigenvalue $\lambda_u$:} the continuous-time growth rate (discrete-time $\mu_u = e^{\lambda_u \Delta t}$);  
3. \textbf{Noise strength $D$:} sets the sharpness of the committor, IV plus residual estimation;  
4. \textbf{Saddle location $x^\ast$:} the control law needs only the offset $\hat\Delta\approx w_u^\top x^\ast$; the full estimate $\hat x^\ast$ (the mean of the accepted samples, shifted along $\hat w_u$ so that $\hat w_u^\top\hat x^\ast=\hat\Delta$) is used only to center the region where control is applied.
To limit bias from nonlinearity, passive samples are accepted only inside an identification region $\mathcal D_\rho=\{x:\|x-x^\ast\|\le\rho\}$, distinct from the task boundaries $a$.
In the double-well and pendulum sweeps, control is also switched off outside this radius around the estimate ($u=0$ if $\|x-\hat x^\ast\|>\rho$ or $|\hat x_u|\ge a$); the oracle uses the same rule with the true $x^\ast$.

\subsection{Committor estimation procedure}
\label{sec:recursive_tracking}

We adopt a recursive, indirect data-enabled approach that simultaneously tracks the unstable direction, growth rate, and noise level from a streaming trajectory by maintaining moving averages of the system's covariance structure.

\begin{proposition}[Population characterization of the unstable direction]
\label{prop:spectral_id}
Let $A_d=\exp(J\Delta t)$ denote the discrete-time transition matrix of the local linearization, and let $C_{pp}$ and $C_{fp}$ denote the population auto- and lagged cross-covariances of the temporal differences used in Algorithm~\ref{alg:recursive_cca_control}. In the noiseless linear case,
\(
C_{fp}=A_d\,C_{pp},
\)
so the whitened predictive operator
\begin{equation}
M:=C_{pp}^{-1/2}C_{fp}C_{pp}^{-1/2}
\end{equation}
is similar to $A_d$. Consequently, if $A_d$ has a simple dominant unstable eigenvalue, the corresponding left eigendirection of $M$ maps back to the unstable left eigendirection of $J$ via
\begin{equation}
\hat w_u \propto C_{pp}^{-1/2}\psi_u .
\end{equation}
In the stochastic case, this relationship is perturbed by the process-noise contribution to $C_{fp}$. Algorithm~\ref{alg:recursive_cca_control} should therefore be interpreted as a population-motivated estimator whose accuracy improves when the unstable signal dominates the noise and when samples are restricted to a neighborhood in which the local linearization is accurate.
\end{proposition}

\begin{proof}
In the noiseless linear setting, temporal differences evolve according to the same transition matrix $A_d=\exp(J\Delta t)$, so $p_{t+1}=A_d p_t$ and hence $C_{fp}=A_d C_{pp}$. Therefore
\(
M=C_{pp}^{-1/2}A_d C_{pp}^{1/2},
\)
which is similar to $A_d$. The mapped-back left eigendirection $C_{pp}^{-1/2}\psi_u$ therefore coincides with the unstable left eigendirection of $A_d$, and hence of $J$, up to scale and sign. In the stochastic case an additive noise term enters $C_{fp}$, so the equality is no longer exact.
\end{proof}

\textbf{Removing the fixed point from the direction and growth-rate estimates.}
We work with lagged temporal differences $p_t=x_t-x_{t-\tau}$, which cancel the offset $x^\ast$, so $\hat w_u$ and $\hat\lambda_u$ do not require an estimate of $x^\ast$; the saddle location enters only through $\hat\Delta$ and the center of the control region.

\textbf{Leaky Integration and Spectral Flooring.}
As detailed in Algorithm~\ref{alg:recursive_cca_control}, covariance matrices are updated online via an Exponential Moving Average (EMA) with a discount factor $\gamma \in (0, 1)$, functioning as a temporal leaky integrator. Furthermore, the symmetric inverse square root $C_{pp}^{-1/2}$ is computed with spectral flooring (eigenvalues are floored at $\epsilon$ times the largest eigenvalue). This prevents numerical blowups and stabilizes the estimator even when certain state directions lack excitation.

\begin{algorithm}[h!]
\caption{Estimation for Committor Control}
\label{alg:recursive_cca_control}
\begin{algorithmic}[1]
\State \textbf{Initialize:} Discount factor $\gamma \in (0, 1)$, lag $\tau$, floor $\epsilon > 0$. Set covariances ($C_{pp}, C_{fp}, M_{pc}, M_{pn}$) and means ($\mu_p, \mu_x, \mu_{x+}$) to zero.
\For{each streaming observation $x_{t+1}$}
    \State \textbf{Temporal differences:} 
    $p_t := x_t - x_{t-\tau}, \quad f_t := x_{t+1} - x_{t+1-\tau}$
    \State \textbf{Online EMA covariance updates:}
    $$C_{pp} \gets (1-\gamma)C_{pp} + \gamma (p_t\,p_t^\top)$$
    $$C_{fp} \gets (1-\gamma)C_{fp} + \gamma (f_t\,p_t^\top)$$
    \State \textit{Similarly update means $\mu_p, \mu_x, \mu_{x+}$ and cross-terms $M_{pc}, M_{pn}$ via EMA}
    \State \textbf{Regularized whitening:} compute $C_{pp}^{-1/2}$ via eigendecomposition, flooring eigenvalues at $\epsilon$ times the largest eigenvalue.
    \State \textbf{Whitened lagged cross-covariance:}
    $$M = C_{pp}^{-1/2}\;C_{fp}\;C_{pp}^{-1/2}$$
    \State \textbf{Predictive direction estimate:}
     extract the dominant left eigendirection $M^\top \psi = \mu_{\mathrm{max}} \psi$ and map back to state space
     \vspace{-10pt}
    $$\hat{w}_u = \frac{C_{pp}^{-1/2}\,\psi}{\|C_{pp}^{-1/2}\,\psi\|}$$
\State \textbf{IV regression \& continuous parameters:} Let $\mathrm{Cov}_{pc} = M_{pc} - \mu_p \mu_x^\top$ and $\mathrm{Cov}_{pn} = M_{pn} - \mu_p \mu_{x+}^\top$.
    $$ \hat\mu_u = \frac{\hat{w}_u^\top\,\mathrm{Cov}_{pn}\,\hat{w}_u}{\hat{w}_u^\top\,\mathrm{Cov}_{pc}\,\hat{w}_u}, \qquad \hat\lambda_u = \frac{\ln(\hat\mu_u)}{\Delta t} $$
    $$ \hat\Delta = \frac{\hat{w}_u^\top \mu_{x+} - \hat\mu_u\;\hat{w}_u^\top \mu_x}{1 - \hat\mu_u} $$
    \State \textit{Diffusion estimate from EMA prediction errors}
    $$e_t=\hat{w}_u^\top x_{t+1} - \hat{\mu}_u\,\hat{w}_u^\top x_t - (1-\hat{\mu}_u)\hat{\Delta},$$ $$M_{ee} \leftarrow (1-\gamma)M_{ee} + \gamma\,e_t^2, \quad \hat{D}_\alpha = \frac{M_{ee}}{2\,\Delta t}$$
\State \textbf{Committor-based control ($\hat{x}_u := \hat{w}_u^\top x_t - \hat\Delta$):}
    $$u(x_t) = -\,2\,\hat D_\alpha\, \frac{\exp\!\Big(-\dfrac{\hat\lambda_u\,\hat{x}_u^2}{2\,\hat D_\alpha}\Big)}{\displaystyle\int_{\hat{x}_u}^{a} \exp\!\Big(-\dfrac{\hat\lambda_u\;y^2}{2\,\hat D_\alpha}\Big)\,dy} $$
\EndFor
\end{algorithmic}
\end{algorithm}

\textbf{Growth rate, runtime, and sample size.}
Once $\hat{w}_u$ is identified, $\hat{\lambda}_u$ is estimated by instrumental-variable regression of $\hat w_u^\top x_{t+1}$ on $\hat w_u^\top x_t$, with the projected past differences $\hat w_u^\top p_t$ as instruments; the offset $\hat\Delta\approx w_u^\top x^\ast$ and the projected diffusion $\hat D_\alpha$ follow from the mean residual and the prediction-error variance.
Each streaming update costs $\mathcal{O}(n^2)$ for the covariance updates and $\mathcal{O}(n^3)$ for the whitening eigendecomposition, which our implementation performs at every step; in Python on an Intel i7-1165G7 an update takes about $0.3$~ms for $n\le 10$, $0.45$~ms for $n=20$ and $1.7$~ms for $n=50$, and evaluating the control law about $0.05$~ms, well within the $10$~ms sampling interval.
With a constant discount factor the estimates average over roughly $(2-\gamma)/\gamma$ recent samples; we do not derive finite-sample error bounds, which for correlated data from a non-normal system would also depend on the mixing time and on the conditioning of the eigenvectors.

\section{Numerical Experiments}
\label{sec:numerical_experiments}

We evaluate the committor controller on three stochastic systems with saddle equilibria: a non-normal linear system, a curved double well, and an undamped pendulum. 
In each case we compare two conditions: (i)~\emph{autonomous} (uncontrolled) and (ii)~\emph{data-enabled} (parameters estimated from passive trajectories via Algorithm~\ref{alg:recursive_cca_control}, then frozen).
All simulations use Euler--Maruyama integration with $\Delta t = 0.01$ and $D=0.01$ unless otherwise noted; whitening floors the eigenvalues of $C_{pp}$ at $\epsilon=10^{-6}$ times the largest eigenvalue.

For the data-enabled controller, the parameters are estimated once from a passive (uncontrolled) simulation and then frozen.
The passive simulation runs for $T_{\mathrm{train}}=2500$ steps from $x^\ast+\mathcal U(-0.1,0.1)^n$; whenever the next state leaves the identification region $\|x-x^\ast\|\le\rho$, it is discarded and the simulation restarts at $x^\ast+\mathcal N(0,0.05^2 I)$, with restarts counted in the $2500$ steps.
Algorithm~\ref{alg:recursive_cca_control} is run over the accepted passive samples with step size $\gamma_k=1/k$, where $k$ counts the accepted pairs $(p_t,f_t)$ (equal weights), and its final estimates are frozen; Fig.~\ref{fig:linear}A uses a constant $\gamma=0.01$.
The oracle applies the same committor law with the true local linearization ($w_u$, $\lambda_u$, $x^\ast$) and the true $D$.
Algorithm~\ref{alg:recursive_cca_control} identifies $\hat w_u$ only up to sign; in all experiments the sign is chosen to agree with the true $w_u$ (Section~\ref{sec:discussion} describes how a reward signal could supply it instead).
For $D=0$ the passive data are generated with $D=0.005$, and the controller uses the deterministic limit of Proposition~\ref{prop:det_limit} with the estimated parameters.
Initial conditions are $X_0=x^\ast+\delta_u w_u+\delta_s \bar w_s$, where $\bar w_s$ is a fixed unit vector orthogonal to $w_u$, so that $x_u(0)=\delta_u>0$, with $\delta_u\sim\mathcal U(0.02,\,0.9a)$ and $\delta_s\sim\mathcal U(-0.4a,\,0.4a)$.
A trajectory counts as a success if it reaches $\mathcal A$ before $\mathcal B$ within $T_{\mathrm{sim}}$ steps; at $D=0$, where even the oracle only approaches the separatrix, avoiding $\mathcal B$ counts as success.

\subsection{Linear Saddle}
\label{sec:linear_system}

We first analyze a two-dimensional non-normal linear system, \eqref{eq:linearization}, \eqref{eq:eig}, with $J=\bigl[\begin{smallmatrix}0.9415&0.8117\\11.6593&-6.9415\end{smallmatrix}\bigr]$ ($\lambda_u=2$, $\lambda_s=-8$, eigenvectors $42.7^\circ$ apart), with set boundaries at $\pm a=1.0$, and lag $\tau=10$, Fig.~\ref{fig:committor_2d}B.

\begin{figure}[t]
    \centering
    \vspace*{7.0pt}%
    \begin{overpic}[width=\columnwidth]{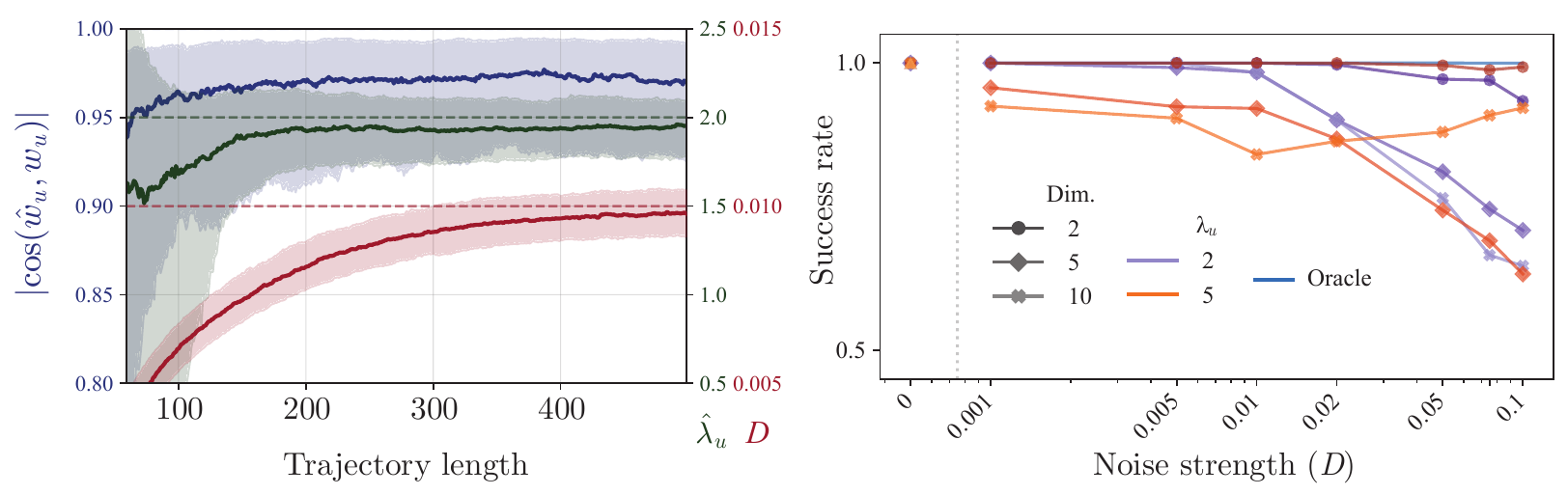}
    \put(0, 28){\Large \textbf{A}}
    \put(50, 28){\Large \textbf{B}}
    \end{overpic}
\caption{Linear saddle.
(\textbf{A})~Convergence of $|\cos(\hat w_u, w_u)|$ (blue), $\hat\lambda_u$ (green), $\hat D$ (red); median $\pm$ interquartile range (IQR).
(\textbf{B})~Data-enabled success rate vs.\ noise~$D$ for random 
linear systems across dimensions and unstable growth rates.
}
\label{fig:linear}
\end{figure}

\paragraph{Parameter convergence}
We track the online estimates $(\hat w_u, \hat\lambda_u, \hat D\coloneqq \hat D_\alpha)$ over $500$ steps across $1000$ runs. The estimated direction $|\cos(\hat w_u, w_u)|$ converges to $1$ rapidly, followed by $\hat\lambda_u$ and $\hat D$ (Fig.~\ref{fig:linear}A).
The direction estimate $|\cos(\hat w_u, w_u)| > 0.95$ is achieved 
within approximately $50$ updates (i.e., $50\,\Delta t = 0.5$ time units), after which the eigenvalue and noise estimates converge over $\sim\!200$ steps.

\paragraph{Direction estimate robustness}
To assess Algorithm~\ref{alg:recursive_cca_control} beyond the noiseless regime of Proposition~\ref{prop:spectral_id}, we sweep $D$ from $0$ to $1$ estimating $\hat w_u$ from each of $1000$ independent passive simulations of $5000$ steps ($\tau=20$).
The median angular error $\angle(\hat w_u, w_u)$ remains below $5^\circ$ across three orders of magnitude ($D\in[10^{-3}, 10^{-1}]$) and degrades to ${\sim}16^\circ$ only when noise-driven excursions become comparable to the boundary distance ($D\ge 0.5$).

\begin{figure}[t]
\centering
\vspace*{7.0pt}%
\begin{overpic}[width=0.48\textwidth]{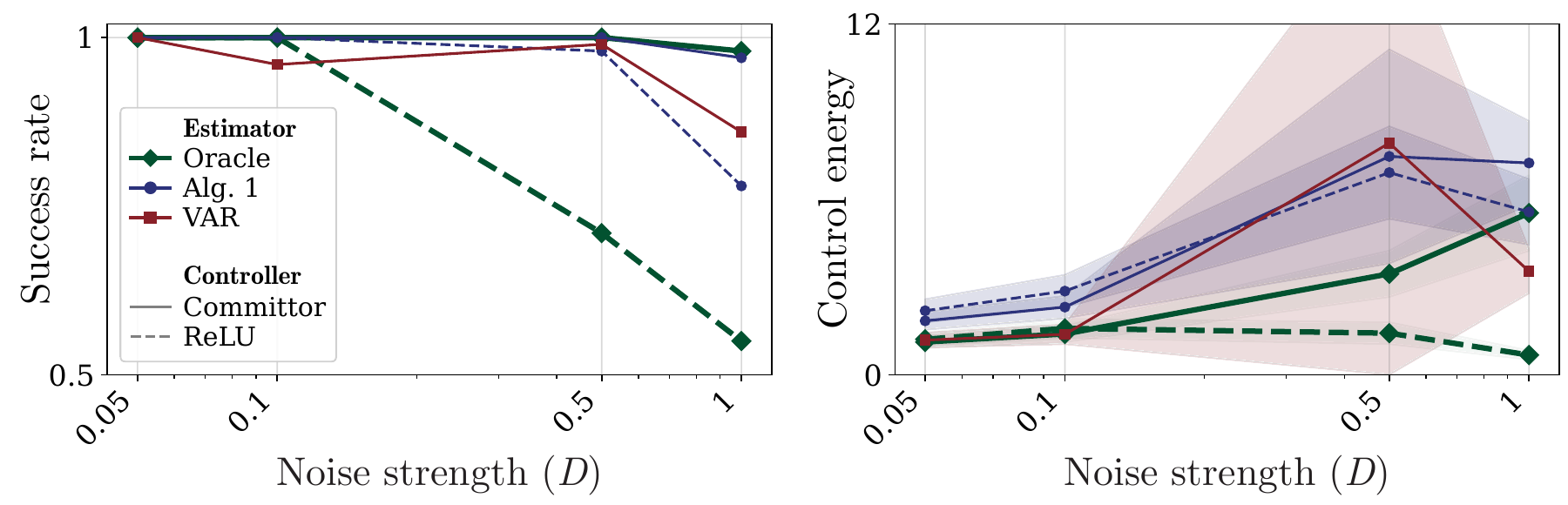}
\put(0, 28){\Large \textbf{A}}
\put(50, 28){\Large \textbf{B}}
\end{overpic}
\caption{
Baseline comparison on the linear saddle ($100$ trajectories per noise level).
(\textbf{A})~Fraction of trajectories reaching $\mathcal A$.
(\textbf{B})~Mean control energy $\int\|u\|^2\,dt$ of successful trajectories, with 95\% confidence bands.
Color: parameters from the true system (Oracle), Algorithm~\ref{alg:recursive_cca_control} (Alg.~1) or VAR(1); solid: committor law~\eqref{eq:optimal_scalar_feedback_closed_form}; dashed: its small-noise (ReLU) limit~\eqref{eq:relu_limit}.
}

\label{fig:baseline_ablations}
\vspace{-15pt}
\end{figure}

\paragraph{Dimensionality and growth-rate scaling}
We generate one random linear saddle $A=Q\,\mathrm{diag}(\lambda_u,\lambda_2,\dots,\lambda_n)\,Q^{-1}$ for each $n\in\{2,5,10\}$ and $\lambda_u\in\{2,5\}$, with stable eigenvalues $\lambda_i\sim\mathcal U(-5,-1)$ and Gaussian $Q$ redrawn until $\mathrm{cond}(Q)\le 10$; we use $a=0.5$, $\tau=10$, and the same noise sweep ($1000$ trajectories, each simulated for $5000$ steps).
Success rates stay above $0.89$ for $D\le 0.02$ in all tested dimensions and decline at higher noise for $n=10$ (to $0.46$--$0.58$ at $D=0.1$), where the oracle performs well (Fig.~\ref{fig:linear}B).

\paragraph{Baseline controller comparison}
\label{sec:baseline_comparison}
We compare the committor law with its small-noise limit~\eqref{eq:relu_limit} (ReLU), each built from the true parameters (oracle) or from Algorithm~\ref{alg:recursive_cca_control}, and the committor law built from a direct VAR(1) fit, for $D\in\{0.05,0.1,0.5,1\}$ (Fig.~\ref{fig:baseline_ablations}).
The committor law matches or exceeds the success rate of its ReLU limit at every noise level; at $D=1$ the gap is $0.98$ vs.\ $0.55$ (oracle) and $0.97$ vs.\ $0.78$ (Algorithm~\ref{alg:recursive_cca_control}).

\subsection{Double Well} 
\label{sec:double_well}

\begin{figure}[t]
    \centering
    \vspace*{4.5pt}%
    \begin{overpic}[width=0.38\textwidth]{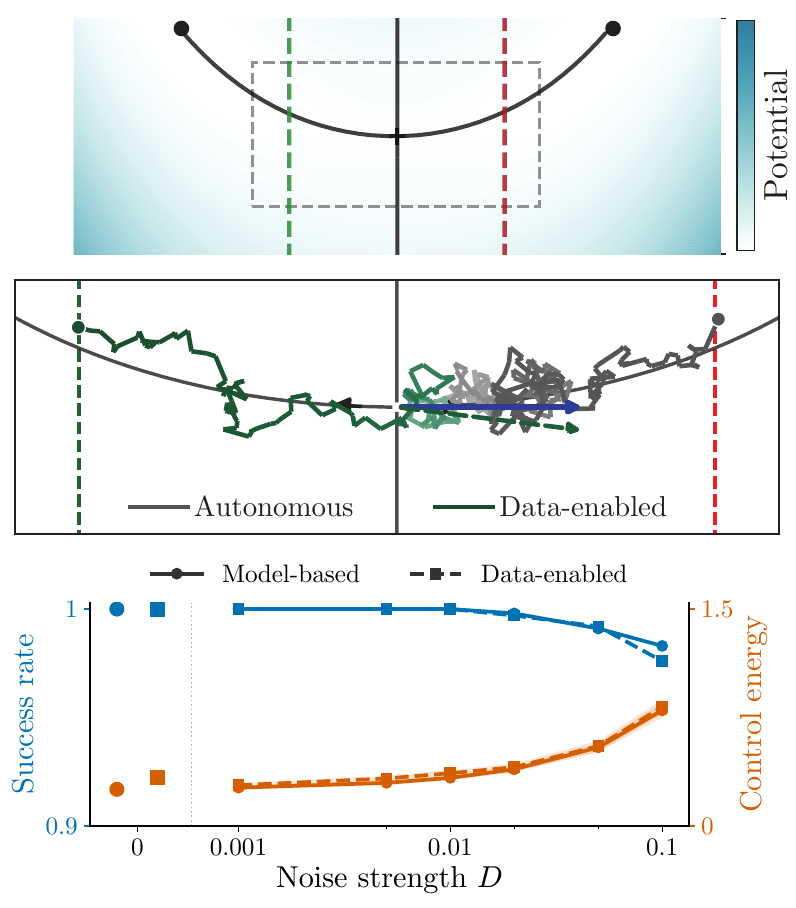}
    \put(0, 95){\Large \textbf{A}}
    \put(0, 70){\Large \textbf{B}}
    \put(0, 34){\Large \textbf{C}}
    \end{overpic}
\caption{Double well.
(\textbf{A})~Global view: state transfer from well $B$ to well $A$ via the saddle; the square marks the trust region.
(\textbf{B})~Trajectory examples near the saddle under autonomous, data-enabled control.
(\textbf{C})~Success rate and mean control energy vs.\ noise strength~$D$.}
\vspace{-15pt}
    \label{fig:double_well}
\end{figure}

Biological decision-making is often modeled as a dynamical system with two stable fixed points representing competing choices~\citep{wong2006recurrent}, equivalent to a double-well potential~\citep{sagodi2025dynamical}. 
Transitions between wells pass through a saddle, making it a natural setting for committor control. In shifted coordinates centered at the saddle, the potential is
$V(X,Y) = \frac{\lambda_u}{4}(X^2-1)^2 - \frac{\lambda_s}{2}(Y-cX^2)^2$
with $\lambda_u=2$, $\lambda_s=-8$, $c=0.5$, Fig.~\ref{fig:double_well}A.   
The overdamped drift $f=-\nabla V$ yields a saddle at the origin with $J = \mathrm{diag}(\lambda_u, \lambda_s)$ and $w_u = e_1$, flanked by stable wells at $(\pm1, c)$, set 
boundaries at $X=\pm 0.5$, lag $\tau=10$, $\rho=0.5$, Fig.~\ref{fig:double_well}B.

Despite the nonlinear curvature of the unstable manifold, the data-enabled controller closely matches the oracle in success rate and energy expenditure across the noise sweep ($1000$ trajectories per level, $T_{\mathrm{sim}}=2000$), Fig.~\ref{fig:double_well}C.

\paragraph{Trust-region for nonlinear curvature}
\label{sec:trust_region_ablation}
To test the identification region against nonlinear bias, we vary its radius $\rho$ in the double well (Table~\ref{tab:neighborhood_ablation}); only the passive training data are restricted to $\rho$. 
For this ablation the estimator uses $\tau=2$ and $5000$ passive steps, and each controller is evaluated on $1000$ trajectories.
A small radius ($\rho=0.1$) yields a poor growth-rate estimate ($\hat\lambda_u$ clipped at $0$), so the controller barely acts and success drops to $12\%$.
Large radii ($\rho=1.0$, or no restriction) include data far from the saddle, where the linearization is inaccurate, and the estimates degrade.

\begin{table}[ht]
    \vspace*{4.5pt}%
    \centering
\caption{Identification radius $\rho$ in the double well ($\tau=2$, $5000$ passive steps, $1000$ test trajectories; energy averaged over successful trajectories)}
    \label{tab:neighborhood_ablation}
    \begin{tabular}{lccccc}
        \toprule
        & \multicolumn{3}{c}{\textbf{Estimation Error}} & & \\
        \cmidrule(lr){2-4}
        \textbf{Config.} & $|\Delta \lambda_u|$ & $\angle(\hat{w}_u, w_u)$ & $|\Delta D|$ & \textbf{Success} & \textbf{Energy} \\
        \midrule
        $\rho=0.1$    & 2.00 & $27.7^\circ$ & 0.0006 & 0.12 & 0.00 \\
        $\rho=0.25$   & 0.47 & $10.1^\circ$ & 0.0003 & 1.00 & 0.32 \\
        $\rho=0.5$    & 0.52 & $6.1^\circ$  & 0.0002 & 1.00 & 0.30 \\
        $\rho=1.0$    & 1.21 & $13.0^\circ$ & 0.0003 & 0.39 & 0.10 \\
        Ungated       & 2.00 & $46.2^\circ$ & 0.0586 & 0.08 & 0.00 \\
        \bottomrule
    \end{tabular}
\vspace{-10pt}
\end{table}

\subsection{Pendulum}

\begin{figure}[t]
    \centering
    \vspace*{4.5pt}%
    \begin{overpic}[width=0.4\textwidth]{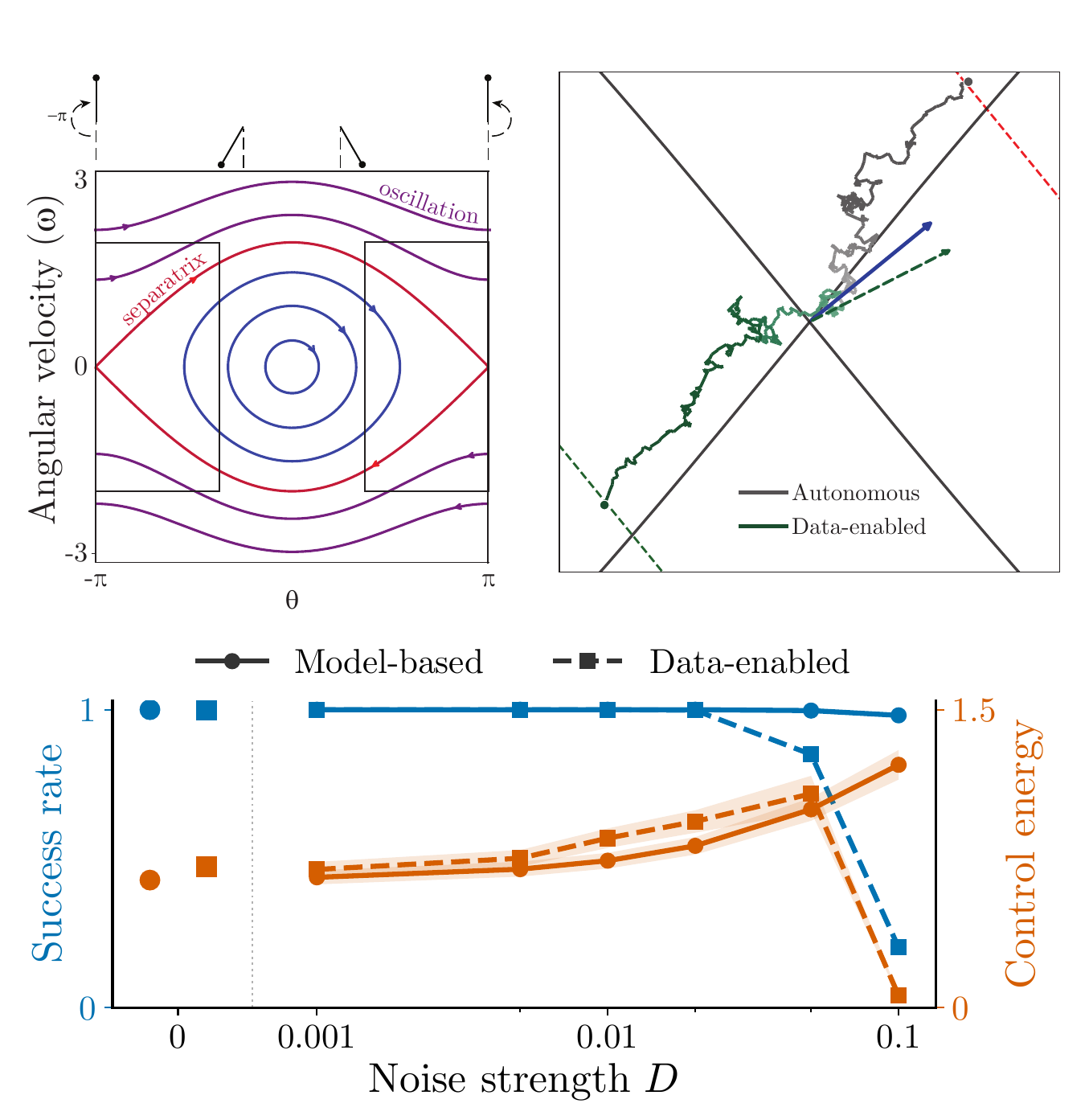}
    \put(0.7, 94.4){\Large \textbf{A}}
    \put(50.4, 94.4){\Large \textbf{B}}
    \put(0.7, 39.1){\Large \textbf{C}}
    \end{overpic}
\caption{Pendulum at the inverted equilibrium.
(\textbf{A})~Phase portrait ($2\pi$-periodic in $\theta$); the square marks the trust region around $(\pi,0)$.
(\textbf{B})~Trajectory examples near the saddle showing separatrices (black), desired/undesired boundaries (green/red dashed), and the left unstable eigenvector $w_u^\top$.
(\textbf{C})~Success rate and mean control energy. %
}
\label{fig:pendulum}
\vspace{-15pt}
\end{figure}

The inverted pendulum models the stance phase of bipedal locomotion~\citep{kuo2007six}, where the center of mass vaults over the stance leg. 
The reach--avoid task corresponds to completing the step in the forward direction: steering the fall toward the desired side of the upright equilibrium before the system escapes to the opposite side, Fig.~\ref{fig:pendulum}A.
The dynamics $\dot\theta=\omega$, $\dot\omega = -(g/\ell)\sin\theta$ have an unstable equilibrium at $(\pi,0)$ with $J = \bigl[\begin{smallmatrix}0&1\\g/\ell&0\end{smallmatrix}\bigr]$, eigenvalues $\pm\sqrt{g/\ell}$, and $w_u^\top \propto [\sqrt{g/\ell}\;\;1]$. 
We set $g=1.5$, $\ell=1$. 
As in the other examples, control enters along $b=w_u$, acting on both $\theta$ and $\omega$; this is an idealized state actuation, not a torque-only input.
Boundaries at $a=1.0$ and lag $\tau=30$, $\rho=1$, Fig.~\ref{fig:pendulum}B.
The data-enabled controller matches the oracle's success rate up to $D=0.02$ but degrades at higher noise (success $0.85$ at $D=0.05$ and $0.20$ at $D=0.1$, against at least $0.98$ for the oracle), where the frozen estimates deteriorate ($\hat\lambda_u=0.18$ and a $50^\circ$ direction error at $D=0.1$), Fig.~\ref{fig:pendulum}C.

\section{Discussion}
\label{sec:discussion}

By framing neuronal function as optimal stochastic control near saddle equilibria, our framework suggests several testable predictions for neural recordings near saddle-like decision dynamics: (i)~neuronal receptive fields should align with the left unstable eigenvector of the local dynamics explaining rectified responses as activating on the undesired side and remaining silent on the desired side; (ii)~the gain of this active branch should scale proportionally to the local instability rate, $2\lambda_u$; and (iii)~at higher ambient noise levels, the activation threshold should soften, transitioning from a sharp ReLU to the smooth profile defined in~\eqref{eq:optimal_scalar_feedback_closed_form}.

For $m > 1$ unstable modes stacked in $W_u \in \mathbb{R}^{n \times m}$, the reduced dynamics $z = W_u^\top (x-x^\ast)$ satisfy an $m$-D PDE. 
Writing the reduced noise as $\sqrt{2}\,G\,dW_t$ with $\Sigma_u=GG^\top$ ($\Sigma_u=D\,W_u^\top W_u$ for isotropic noise), actuation $B_u=W_u^\top B$ and cost $\tfrac12u^\top Ru$, the matching condition $B_uR^{-1}B_u^\top=\Sigma_u/D_0$ for a scalar $D_0>0$ lets the Hopf--Cole transform yield $u^*(z)=2D_0R^{-1}B_u^\top\nabla_z\log q(z)$, though this loses closed-form tractability.
For high-dimensional systems, adaptive sampling schemes have recently been leveraged to efficiently compute committor functions~\cite{lin2025deep}.

Our analysis in Sections~III--VI assumes isotropic diffusion. Extending the reduced one-dimensional committor formula to anisotropic diffusion is straightforward when only the projected diffusion along $w_u$ enters the effective problem; the general matrix-valued case is left for future work. Furthermore, the sign ambiguity in identifying $w_u$ can be resolved using a sparse binary reward signal. By assigning a valence label $r_k \in \{+1, -1\}$ to trajectories reaching an absorbing set, the correct orientation is fixed via $\mathrm{sign}(w_u) \leftarrow \mathrm{sign}\!\big(\sum_k r_k\, w_u^\top x_k^{\text{exit}}\big)$. This requires only one bit per terminated trajectory.

Where it succeeded, the data-enabled controller used somewhat more control energy than the oracle (up to about $15\%$). 
Its performance is limited by the frozen estimates: in the pendulum at $D=0.1$, likely because noise carries the passive data beyond the region where the linearization is accurate, $\hat\lambda_u$ and $\hat w_u$ degraded so much that the controller applied little control and mostly failed.
This highlights the need for mechanisms that restrict observations to a trust region around the saddle (e.g., coordinate gating or robust regression).
Finally, the boundary half-width $a$ is determined by the geometry of the reach–avoid task and is treated as a given throughout our analysis. 
It could in principle be estimated from passive trajectory data: the absorbing sets correspond to regions where trajectories commit to one attractor, identifiable from the stationary density or from the locations at which trajectories leave the saddle neighborhood.
If $a$ were also estimated, the finite-noise controller would be entirely data-enabled, and the predicted softening of the activation threshold could be tested in neural recordings.

Bridging the gap between this control algorithm and a biological implementation remains an important direction for future work. While our streaming estimator updates covariance matrices online, it does not yet utilize biologically realistic synaptic plasticity rules. Approximating the data-enabled updates via Hebbian or Oja-type rules~\citep{pehlevan2014hebbian} would tighten the link between committor control and implementable neural circuitry. 
The controller need not map to a single neuron; when multiple unstable modes are locally present, a neuronal circuit could collectively implement the feedback law, with individual neurons computing different projections as was done for static dimensionality reduction and manifold tiling~\citep{pehlevan2014hebbian}.
Physical biological implementations also face actuator saturation (capping the feedback output $u(x_t)$ at a maximum value) and feedback delay $\tau_d$: for the linear undesired-side branch, $\dot x_u=\lambda_u x_u-2\lambda_u x_u(t-\tau_d)$ loses stability when $\tau_d>\pi/(3\sqrt3\,\lambda_u)$.

\section{Conclusion}

We studied local stochastic reach--avoid control near saddle equilibria with a single unstable mode. For scalar actuation aligned with the unstable left eigenvector, we derived an exact one-dimensional committor-based feedback law and showed that its small-noise limit is a one-sided linear controller. 
We paired this theoretical result with a data-enabled estimation algorithm, using autonomous trajectories to infer local dynamics and approaching oracle performance in the tested reach--avoid tasks.
The results identify both the promise and the limits of local committor control: performance is strong when identification remains confined to the locally linear regime and degrades when estimator bias is induced by nonlocal excursions. 
Finally, the small-noise limit provides a control-theoretic interpretation of rectified responses near unstable dynamics.

\bibliographystyle{IEEEtran}
\bibliography{refs}

\begin{thebibliography}{10}
\providecommand{\url}[1]{#1}
\csname url@samestyle\endcsname
\providecommand{\newblock}{\relax}
\providecommand{\bibinfo}[2]{#2}
\providecommand{\BIBentrySTDinterwordspacing}{\spaceskip=0pt\relax}
\providecommand{\BIBentryALTinterwordstretchfactor}{4}
\providecommand{\BIBentryALTinterwordspacing}{\spaceskip=\fontdimen2\font plus
\BIBentryALTinterwordstretchfactor\fontdimen3\font minus
  \fontdimen4\font\relax}
\providecommand{\BIBforeignlanguage}[2]{{%
\expandafter\ifx\csname l@#1\endcsname\relax
\typeout{** WARNING: IEEEtran.bst: No hyphenation pattern has been}%
\typeout{** loaded for the language `#1'. Using the pattern for}%
\typeout{** the default language instead.}%
\else
\language=\csname l@#1\endcsname
\fi
#2}}
\providecommand{\BIBdecl}{\relax}
\BIBdecl

\bibitem{moore2024neuron}
J.~J. Moore, A.~Genkin, M.~Tournoy, J.~L. Pughe-Sanford, R.~de~Ruyter~van
  Steveninck, and D.~B. Chklovskii, ``The neuron as a direct data-driven
  controller,'' \emph{PNAS}, vol. 121, no.~27, p. e2311893121, 2024.

\bibitem{madhav2020synergy}
M.~S. Madhav and N.~J. Cowan, ``The synergy between neuroscience and control
  theory: The nervous system as inspiration for hard control challenges,''
  \emph{Annual Review of Control, Robotics, and Autonomous Systems}, vol.~3,
  no.~1, pp. 243--267, 2020.

\bibitem{jordan1996computational}
M.~I. Jordan, ``Computational aspects of motor control and motor learning,''
  \emph{Handbook of Perception and Action}, vol.~2, pp. 71--120, 1996.

\bibitem{kao2021optimal}
T.-C. Kao, M.~S. Sadabadi, and G.~Hennequin, ``Optimal anticipatory control as
  a theory of motor preparation: A thalamo-cortical circuit model,''
  \emph{Neuron}, vol. 109, no.~9, pp. 1567--1581, 2021.

\bibitem{damiani2024stochastic}
F.~Damiani, A.~Anzai, J.~Drugowitsch, G.~DeAngelis, and R.~Moreno~Bote,
  ``Stochastic optimal control and estimation with multiplicative and internal
  noise,'' \emph{Advances in Neural Information Processing Systems}, vol.~37,
  pp. 123\,291--123\,327, 2024.

\bibitem{costa2024optimal}
T.~Costa, J.~R. Casti{\~n}eiras~de Saa, and A.~Renart, ``Optimal control of
  spiking neural networks,'' \emph{bioRxiv preprint
  doi:10.1101/2024.10.02.616330}, 2024.

\bibitem{deneve2016efficient}
S.~Den{\`e}ve and C.~K. Machens, ``Efficient codes and balanced networks,''
  \emph{Nature neuroscience}, vol.~19, no.~3, pp. 375--382, 2016.

\bibitem{ChunGrusslerLee_COSYNE2025}
C.~Chun, C.~Grussler, and D.~Lee, ``Decision boundaries for {Bang-Off} neurons
  as optimal controllers,'' in \emph{Computational and Systems Neuroscience
  (COSYNE) Conference Abstracts}, 2025, abstract.

\bibitem{behera2026}
A.~Behera, M.~Kyrpychov, A.~Ryazhapov, and D.~B. Chklovskii, ``Nonlinear
  neurons as optimal controllers near dynamical saddles,'' in \emph{European
  Control Conference (ECC)}.\hskip 1em plus 0.5em minus 0.4em\relax
  \textit{IEEE}, 2026, pp. 2390--2397.

\bibitem{pughe2025neurons}
J.~L. Pughe-Sanford, X.~Ding, J.~J. Moore, A.~M. Sengupta, C.~Epstein,
  P.~Greengard, and D.~Chklovskii, ``Neurons as detectors of coherent sets in
  sensory dynamics,'' in \emph{The Thirty-ninth Annual Conference on Neural
  Information Processing Systems}, 2025.

\bibitem{zhang2016effective}
W.~Zhang, C.~Hartmann, and C.~Sch{\"u}tte, ``Effective dynamics along given
  reaction coordinates, and reaction rate theory,'' \emph{Faraday discussions},
  vol. 195, pp. 365--394, 2016.

\bibitem{yuan2024optimal}
J.~Yuan, A.~Shah, C.~Bentz, and M.~Cameron, ``Optimal control for sampling the
  transition path process and estimating rates,'' \emph{Communications in
  Nonlinear Science and Numerical Simulation}, vol. 129, p. 107701, 2024.

\bibitem{gao2023transition}
Y.~Gao, T.~Li, X.~Li, and J.-G. Liu, ``Transition path theory for {Langevin}
  dynamics on manifolds: Optimal control and data-driven solver,''
  \emph{Multiscale Modeling \& Simulation}, vol.~21, no.~1, pp. 1--33, 2023.

\bibitem{vanden2006towards}
W.~E and E.~Vanden-Eijnden, ``Towards a theory of transition paths,''
  \emph{Journal of Statistical Physics}, vol. 123, no.~3, pp. 503--523, 2006.

\bibitem{aastrom2021feedback}
K.~J. {\AA}str{\"o}m and R.~M. Murray, \emph{Feedback systems: An introduction
  for scientists and engineers}.\hskip 1em plus 0.5em minus 0.4em\relax
  Princeton university press, 2021.

\bibitem{willems2005note}
J.~C. Willems, P.~Rapisarda, I.~Markovsky, and B.~L. De~Moor, ``A note on
  persistency of excitation,'' \emph{Systems \& Control Letters}, vol.~54,
  no.~4, pp. 325--329, 2005.

\bibitem{wong2006recurrent}
K.-F. Wong and X.-J. Wang, ``A recurrent network mechanism of time integration
  in perceptual decisions,'' \emph{Journal of Neuroscience}, vol.~26, no.~4,
  pp. 1314--1328, 2006.

\bibitem{sagodi2025dynamical}
{\'{A}}.~S{\'{a}}godi and I.~M. Park, ``Dynamical archetype analysis:
  Autonomous computation,'' \emph{arXiv preprint arXiv:2507.05505}, 2025.

\bibitem{kuo2007six}
A.~D. Kuo, ``The six determinants of gait and the inverted pendulum analogy: A
  dynamic walking perspective,'' \emph{Human Movement Science}, vol.~26, no.~4,
  pp. 617--656, 2007.

\bibitem{lin2025deep}
B.~Lin and W.~Ren, ``A deep learning method for computing committor functions
  with adaptive sampling,'' \emph{SIAM Journal on Scientific Computing},
  vol.~47, no.~5, pp. C1091--C1114, 2025.

\bibitem{pehlevan2014hebbian}
C.~Pehlevan and D.~B. Chklovskii, ``A {Hebbian}/anti-{Hebbian} network derived
  from online non-negative matrix factorization can cluster and discover sparse
  features,'' in \emph{2014 48th Asilomar Conference on Signals, Systems and
  Computers}.\hskip 1em plus 0.5em minus 0.4em\relax \textit{IEEE}, 2014, pp.
  769--775.

\end{thebibliography}
\end{document}